\documentclass[sigconf,natbib=true,nonacm=true]{acmart}

\setcopyright{none}
\renewcommand\footnotetextcopyrightpermission[1]{}
\usepackage{booktabs}
\usepackage{tabularx}
\usepackage{array}
\usepackage{graphicx}
\usepackage{float}
\usepackage{stfloats}
\usepackage{pgfplots}
\usepgfplotslibrary{groupplots}
\usetikzlibrary{calc}
\pgfplotsset{compat=1.18}

\newcolumntype{Y}{>{\raggedright\arraybackslash}X}
\newcommand{\metric}{\$/100NC}

\title{Turning Open-Ended LLM Exploration into Deployable Ablations: A Cost Study of Product Attribute Correction}

\author{Gouillermo Mosse}
\affiliation{\institution{Wayfair}\country{USA}}
\email{gmosse@wayfair.com}

\author{Omer Lang}
\affiliation{\institution{Wayfair}\country{USA}}
\email{olang1@wayfair.com}

\author{Nicholas Coleman}
\affiliation{\institution{Wayfair}\country{USA}}
\email{nicoleman@wayfair.com}

\author{Ashequl Qadir}
\affiliation{\institution{Wayfair}\country{USA}}
\email{aqadir@wayfair.com}

\author{Carolyn Phillips}
\affiliation{\institution{Wayfair}\country{USA}}
\email{cphillips6@wayfair.com}

\author{Ryan Maunu}
\affiliation{\institution{Wayfair}\country{USA}}
\email{rmaunu@wayfair.com}

\begin{abstract}
Catalog data quality increasingly depends on large language models, and once a model is chosen, the cost of running it well is shaped heavily by how prompts, context, and image inputs are assembled around it. This work reports a deployment-oriented study of an attribute-tag correction system operating over a retail catalog of tens of millions of products. We draw $16{,}030$ product--attribute tuples and partition them into three frozen splits for exploration, ablation, and final testing. An agentic experimentation loop, run under a fixed accuracy-and-cost harness, produces $142$ candidate system configurations; a separate comparative-analysis pass distills those runs into a small set of recurring design dimensions. Because the exploration phase varies many things at once---including the base model---its winning configurations are not directly shippable. To recover attributable, one-at-a-time effects, we freeze the predictive model (Gemini 3.1 Flash Lite preview) and run a $96$-configuration factorial grid covering seven design contrasts, estimating each factor through matched on-off comparisons. Four interventions carry the gains: actionable definitions, image-grid compression, SKU-level tag separation, and tag-type routing. Scoring cost as dollars spent per 100 net correct edits (correct automatic edits minus incorrect ones), a monotone rollout path assembled from these factors lowers held-out cost from \$0.556 to \$0.210 per 100 net corrections---a 62\% reduction over the production baseline---while giving each change an order for incremental deployment and rollback.
\end{abstract}


\begin{document}
\maketitle

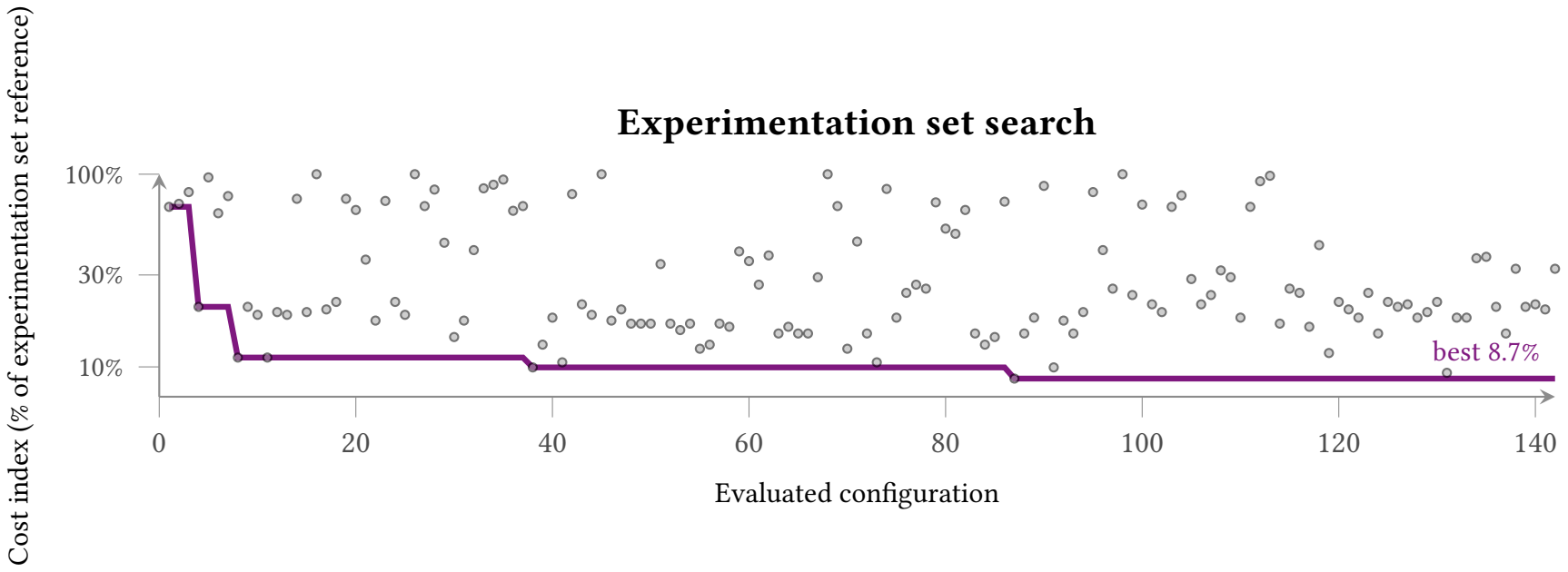
\begin{figure*}[!t]
  \centering
  \begin{tikzpicture}
\definecolor{wfPurple}{HTML}{7F187F}
\definecolor{wfMuted}{HTML}{665F73}
\definecolor{wfGrid}{HTML}{DED5E6}
\begin{axis}[
  width=0.66\textwidth,
  height=0.18\textwidth,
  ymode=log,
  ymin=7, ymax=100,
  ytick={10,30,100},
  yticklabels={10\%,30\%,100\%},
  grid=none,
  axis lines=left,
  tick align=outside,
  minor tick num=0,
  axis line style={draw=black!45},
  tick style={draw=black!45},
  tick label style={font=\scriptsize, color=black!70},
  title style={font=\bfseries\small, yshift=-1mm},
  label style={font=\scriptsize},
  xlabel={Evaluated configuration},
  ylabel={Cost index (\% of experimentation set reference)},
  title={Experimentation set search},
  xmin=0, xmax=142,
  clip=true,
]
\addplot[only marks, mark=*, mark size=0.85pt, draw=none, fill=black!35, opacity=0.55] table[x=config_index, y=clipped_cost_index_pct] {data/exploration_phase_points.dat};
\addplot[wfPurple, very thick] table[x=config_index, y=running_best_clipped_pct] {data/exploration_phase_points.dat};
\node[anchor=south east, font=\scriptsize, text=wfPurple] at (axis cs:142, 8.9000) {best 8.7\%};
\end{axis}
\end{tikzpicture}
  \caption{Design search on the experimentation set ($1{,}018$ tag tuples). Dots are evaluated configurations; the purple line tracks the running-best \metric{} normalized to the experimentation set reference on a log-scaled y-axis. These runs supply candidate factors for the controlled ablation study.}
  \label{fig:designsearch}
\end{figure*}

\section{Introduction}

In e-commerce product catalogs, incorrect or missing attribute tags (e.g., material, color, size, shape) negatively impact findability, relevance, and conversion. Product attributes are structured catalog knowledge about products, consumed by search, recommendation, filtering, comparison, compliance, and downstream business rules. Under operational cost constraints, validation is an information-quality and knowledge-maintenance problem. Prior work observes that retailer-supplied attribute values are often inaccurate, and that correcting them improves shopper experience and recommendation quality at scale \citep{wang2020attributevalidation}. Attribute extraction research likewise treats attribute values as essential for product ranking, retrieval, recommendation, search, and comparison \citep{yang2022mave,zhang2022oamine}.

Successfully using large language models (LLMs) and vision-language models (VLMs) for catalog data validation depends on design factors beyond base model choice. Although model choice matters, this paper focuses on optimization techniques rather than model selection, and fixes Gemini 3.1 Flash Lite preview as the predictive model to isolate other design factors. Attribute definition mode, image-grid compression, SKU-level tag separation, and tag-type routing can each change correction cost, with the largest individual step reducing cost per correction by tens of percent. AI-assisted exploration can find promising configurations quickly, but a top-ranked configuration that bundles multiple changes is hard to deploy confidently, as it does not identify which design factor caused the improvement, which factor to deploy first, or what to roll back after a regression.

We make AI-assisted design exploration deployable by converting it into a controlled ablation study and deployment path. We measure cost per 100 net corrections (\metric{}), where net corrections are the number of corrective edits made to the catalog minus the number of erroneous edits made. On the held-out test set, the selected deployment path reduces cost per 100 net corrections relative to the production baseline. Our contributions are: (1) a method that turns AI-assisted exploration into controlled ablation evidence; (2) a study of four high-impact design factors (actionable definitions, image-grid compression, SKU-level tag separation, and tag-type routing) in one validator implementation; and (3) a measured implementation path for incremental rollout and rollback.

\section{Background and Related Work}

Catalog validation exposes several cost levers studied in broader LLM systems work: routing among models, compiling prompts against task metrics, compressing prompts, and packing visual evidence more efficiently \citep{chen2023frugalgpt,ong2024routellm,khattab2024dspy,jiang2023llmlingua,kim2024imagegrid,xu2025collageprompt}. These techniques were originally developed for general LLM and vision-language applications, but they map naturally to product attribute validation, where decisions rely on attribute definitions, product information, and model inference. Here, we review the approaches most relevant to our setting and distinguish methods that reduce cost through model selection from the prompt- and input-level interventions examined in this study.

\paragraph{Multimodal input pricing and image-grid prompting.}
Modern multimodal APIs often tokenize images with a per-image base overhead plus per-tile or per-area costs, so consolidating many views into one composite image can lower input cost. Image-grid prompting was proposed for zero-shot video question answering (QA) \citep{kim2024imagegrid} and later applied as a cost-efficient strategy for multi-image recognition with vision-language models \citep{xu2025collageprompt}. We apply image-grid compression to product validation and quantify its per-correction effect under a single controlled path.

\paragraph{Prompt compression.}
Learned prompt compression removes low-information tokens from instructions and context to reduce input cost \citep{jiang2023llmlingua}. We compare three definition variants under one validator: full (original tag definitions), compressed (an LLM-generated summary following \citet{jiang2023llmlingua}), and actionable (a heuristic filter retaining decision-relevant phrasing). The comparison separates rewriting that preserves decision content from rewriting that only shortens text.

\paragraph{Cost-aware LLM systems.}
FrugalGPT \citep{chen2023frugalgpt} and RouteLLM \citep{ong2024routellm} reduce inference cost by routing among model tiers using learned predictors. In contrast, we hold the model fixed and isolate prompt and orchestration design factors, keeping each cost reduction attributable to a controlled system change rather than model selection.
Declarative frameworks such as DSPy compile language-model pipelines by optimizing against a metric \citep{khattab2024dspy}; we keep a human reviewer in the loop and prioritize controlled per-factor comparisons.

Autoresearch-style workflows similarly put an LLM agent in a loop that proposes code changes, runs fixed-budget experiments, reads a metric, and keeps or discards changes \citep{karpathy2026autoresearch,ferreira2026autoresearch}. Our framework borrows the fixed-harness, metric-driven loop but is domain-specific rather than a generic autoresearch harness: catalog validation requires frozen tag-tuple splits, human labels, cost accounting, artifact validation, and controlled ablations before deployment.

\section{Experimentation Framework}

Catalog validation systems can be used in multiple operating modes, including supplier review, where suggested corrections are sent to suppliers for review, and autocorrection, where accepted suggestions are applied automatically to the catalog. This study evaluates autocorrection: when the validator returns a replacement value, that value is treated as an automatic catalog edit. A validation task consists of a product identifier, an attribute tag identifier, and the current catalog value for that tag. For each task, the validator decides whether the current value is correct; if it judges the value incorrect, it may return a replacement value. Automatic replacements can fix incorrect catalog values, but they can also introduce errors by replacing values that were already correct or by choosing the wrong replacement.

The primary metric is cost per 100 net corrections. Ground truth is derived from human review. Net corrections are correct automatic edits minus incorrect automatic edits, $\mathrm{NC}=E_{\mathrm{correct}}-E_{\mathrm{wrong}}$, where correctness is judged against ground truth. Incorrect automatic edits include wrong replacements for true catalog errors and false-alarm replacements of already-correct values. Let $V$ be validations, $A$ the autocorrection rate, $P_e$ the fraction of automatic replacements targeting true catalog errors, and $P_v$ the replacement-value precision for those true-error replacements. With complete labels, $M=AV$ replacements are attempted and $C=P_eP_vM$ are correct, so $\mathrm{NC}=C-(M-C)=M(2P_eP_v-1)=VA(2P_eP_v-1)$. We observe $A$ over all validations and estimate $P_e$ and $P_v$ from labeled/evaluable outcomes. For total LLM API spend $S$, cost per net correction is $S/\mathrm{NC}$; the reported metric scales this to $100$ net corrections as $100S/\mathrm{NC}$ and is denoted \metric{}. Lower values are better. Model variants with non-positive $\mathrm{NC}$ are rejected; $S$ is computed from per-call token usage and per-token rates.

We sampled $16{,}030$ product attribute tuples (or ``tag tuples'') from the catalog and split them into three sets. Each tuple includes a product identifier, an attribute tag identifier, and the current attribute tag value. Each validator receives product information (images, product name, product class, description, feature bullets, assembly guides, and videos) and attribute tag metadata (tag name, tag type, tag definition, allowed values, and value definitions). Systems differ in how they select, transform, batch, route, and format this information in prompts submitted to the LLM API. Human labels are used only for metric calculation, not as input to the validators.
\begin{itemize}
\item \textbf{Experimentation set} ($1{,}018$ tag tuples): used for broad AI-assisted configuration search and hypothesis generation.
\item \textbf{Ablation set} ($5{,}040$ tag tuples): used for the controlled factorial grid after fixing the model to Gemini 3.1 Flash Lite preview.
\item \textbf{Held-out test set} ($9{,}972$ tag tuples): used only after selecting the deployment path, to estimate the final baseline-to-selected-system improvement.
\end{itemize}

The evaluation framework provides the data contract, modular validation layer, accuracy measurement against ground truth, cost calculation from token usage, and shared comparison reports. Within that framework, experimentation set search produced $142$ evaluated configurations varying model and inference choices, image-input choices, in-prompt batching, prompt engineering, supplementary context, and validation architecture. The running-best frontier reached $8.7\%$ of the experimentation set reference cost index.
Because experimentation set runs changed several design choices at once, including model choice, they identify promising directions rather than individual effects. The ablation grid fixes Gemini 3.1 Flash Lite preview and measures deployable changes within one validator implementation.

Open-ended AI-assisted exploration produced useful variations, but the resulting configurations bundled multiple changes, making it unclear which changes were responsible for improvements or safe to deploy independently. We used AI-assisted comparative analysis to impose structure on the $142$ experimentation set configurations in two stages. First, we derived a taxonomy of dimensions and values spanning pre-LLM filtering, LLM phases, multi-phase architecture, SKU-level tag separation, tag-type routing, post-processing, validation batching, easy-first ordering, image-grid compression, reasoning schema, and definition mode. Second, we characterized each configuration against that taxonomy. The ablation study focuses on dimensions that were frequent in the log and implementable as factors in one parameterized validator: definition mode, image-grid compression, SKU-level tag separation, tag-type routing, easy-first ordering, and temporal reasoning.

\section{Controlled Ablation}
\label{sec:ablation}

To turn the taxonomy into ablation evidence, we implemented one parameterized validator and varied image-grid compression, SKU-level tag separation (validating variant-agnostic tags once at SKU level while keeping option-specific tags such as Color or Size variant-specific, with a cap of 5 SKUs per prompt), tag-type routing (using different validation paths by tag type), easy-first ordering, temporal reasoning, and definition mode (full, compressed, actionable, where actionable definitions retain decision rules while removing generic prose). Easy-first ordering is motivated by simultaneous multi-problem stress tests for reasoning models \citep{pan2025rest}; the ablation tests whether analogous ordering effects appear in batched catalog validation. The full-factorial grid tests five binary factors and one three-setting definition factor, yielding $96$ configurations on the ablation set and seven reported comparisons: five binary on-off contrasts plus the two definition-mode contrasts. Configurations shared prompt construction, metric parsing, pricing, output schema checks, and artifact validation. Metric guardrails excluded configurations with missing reports, non-positive estimated net corrections, or undefined \metric{} from the deployment path.

We compute each binary-factor effect as the average matched on-off contrast across otherwise identical configurations. For definition mode, we compare actionable or compressed definitions against full definitions across configurations with identical binary-factor settings. Binary factors have $48$ matched contexts; definition-mode contrasts have $32$ matched contexts because each contrast compares two definition settings under each binary-factor setting. Standard error of the mean (SEM) and paired $t$-test $p$ values are computed from those matched deltas.

For deployment, step A is the production tag-validation configuration rerun in the controlled evaluator; step Z is the best valid ablation set configuration by \metric{}. A forward-stepwise path search orders the changes from A to Z, changing one design factor at a time and using only measured configurations \citep{hastie2020bestsubset}. The selected path was complete and monotone on the ablation set, then rerun on the held-out test set.

\section{Controlled Results}
\label{sec:results}

This section estimates matched effects on the ablation set, then evaluates the selected monotone deployment path on the held-out test set.

\begin{table*}[t]
\caption{Seven matched design-factor comparisons across $96$ ablation set configurations. Mean $\Delta$ is average \metric{} change over matched contexts; negative is better. SEM is the standard error of the matched deltas; paired p uses a paired t-test.}
\label{tab:findings}
\scriptsize
\setlength{\tabcolsep}{2.4pt}
\begin{tabularx}{\textwidth}{@{}>{\raggedright\arraybackslash}p{0.16\textwidth}Yrrrr@{}}
\toprule
Design factor & Description & Mean $\Delta$ & SEM & Paired $p$ & $n$ \\
\midrule
Image-grid compression & Packs selected $512{\times}512$ product thumbnails into composite grids, raising the primary visual budget from up to $16$ separate thumbnails to up to $36$ grid-packed thumbnails per product. This is cheaper on Gemini 3.1 Flash Lite preview because each separate image part pays a minimum image-token overhead; packing many thumbnails into fewer image parts amortizes that overhead. & -\$0.197 & 0.007 & $<.001$ & 48 \\
Actionable definitions & Retains allowed-value guidance that states decision rules and drops generic descriptive prose. This shortens prompts while preserving the instructions needed to judge whether a tag value is correct. & -\$0.095 & 0.008 & $<.001$ & 32 \\
SKU-level tag separation & Groups variants under the same SKU and validates variant-agnostic tags once for the SKU instead of validating each manufacturer part identifier separately. Shared tags such as Commercial Dishwasher Safe or Sloped Ceiling Compatible are redistributed to all relevant variants, while option-specific tags such as Color or Size remain variant-specific. & -\$0.043 & 0.008 & $<.001$ & 48 \\
Tag-type routing & Separates Boolean tags from non-Boolean tags, then batches Boolean tags together on a simpler true/false classification route with up to $50$ tags per call. Before this factor, Boolean and non-Boolean tags used the same verification route capped at $5$ tags per call; non-Boolean tags still use that route, including large-taxonomy tags such as Material, which has a $150$-value taxonomy. & -\$0.038 & 0.007 & $<.001$ & 48 \\
Compressed definitions & Uses a one-time GPT-5.4 compression pass to replace full tag and allowed-value definitions with shorter versions. The cost is a text-only preprocessing pass over the tag and value taxonomy, not a per-product cost, so it is amortized over catalog-scale validation. & -\$0.019 & 0.008 & 0.025 & 32 \\
Temporal reasoning & Asks the model to first infer what value the product evidence supports, then compare that inferred value with the assigned catalog tag. This tests whether separating expected value from final verdict improves correction quality. & -\$0.008 & 0.007 & 0.229 & 48 \\
Easy-first ordering & Sorts tags within a prompt from easier to harder before validation. Tests whether simpler decisions first reduce interference in batched prompts. & +\$0.002 & 0.007 & 0.806 & 48 \\
\bottomrule
\end{tabularx}
\end{table*}

\subsection{Matched Effects}

Table~\ref{tab:findings} reports seven matched comparisons across the $96$ ablation set configurations. Four drive deployment-relevant gains: image-grid compression, actionable definitions, SKU-level tag separation, and tag-type routing.

The ablation set had $1{,}943$ labeled outcomes and $702$ evaluable actions. Image-grid compression produced the largest average reduction (-\$0.197 \metric{}), followed by actionable definitions (-\$0.095), SKU-level tag separation (-\$0.043), and tag-type routing (-\$0.038), all significant at $p<.001$. Compressed definitions, produced by an LLM summarization pass over the original tag definitions \citep{jiang2023llmlingua}, improved slightly over full definitions (-\$0.019 \metric{}, $p=0.025$) but were much weaker than actionable definitions. Temporal reasoning and easy-first ordering had near-zero effects (-\$0.008 and +\$0.002). Image-grid compression helped under all definition modes: -\$0.183 with full definitions, -\$0.202 with compressed definitions, and -\$0.207 with actionable definitions.

\subsection{Held-Out Test Path}

To translate ablation results into deployment, we selected a monotone path from production baseline A to selected configuration Z, the best valid ablation set configuration by \metric{}, and reran it on the held-out test set ($9{,}972$ tag tuples, of which $3{,}447$ have labels). The path reduces cost per 100 net corrections from \$0.556 to \$0.210, a $62\%$ reduction relative to production baseline A.

\begin{table}[H]
\caption{Measured deployment path on the held-out test set. Sug. P is replacement-value precision on evaluable true-error replacements; Flag P is flag precision on labeled tuples; R is recall; \$/100K is API cost per 100,000 tag tuples.}
\label{tab:az}
\scriptsize
\setlength{\tabcolsep}{2.4pt}
\begin{tabularx}{\columnwidth}{@{}lXrrrrr@{}}
\toprule
Step & Change & Sug. P & Flag P & R & \$/100NC & \$/100K \\
\midrule
A & Baseline & 83.9\% & 75.5\% & 83.0\% & \$0.556 & \$44.34 \\
+1 & Actionable definitions & 84.7\% & 75.0\% & 82.7\% & \$0.441 & \$35.08 \\
+2 & Image-grid compression & 82.4\% & 74.6\% & 84.2\% & \$0.257 & \$17.86 \\
+3 & SKU-level tag separation & 82.8\% & 74.4\% & 83.3\% & \$0.221 & \$15.57 \\
Z & Tag-type routing & 82.4\% & 74.7\% & 85.4\% & \$0.210 & \$14.72 \\
\bottomrule
\end{tabularx}
\end{table}

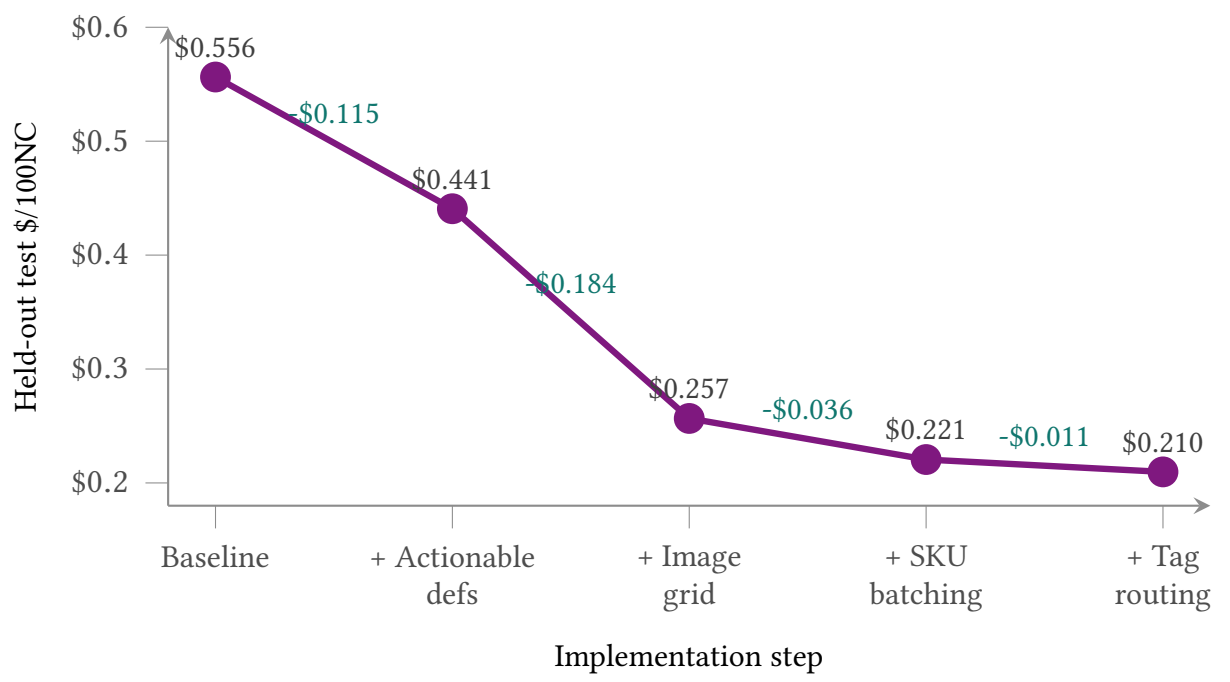
\begin{figure}[!htbp]
  \centering
  \begin{tikzpicture}
\definecolor{wfPurple}{HTML}{7F187F}
\definecolor{wfTeal}{HTML}{0F766E}
\begin{axis}[
  width=\columnwidth,
  height=0.56\columnwidth,
  ymin=0.18, ymax=0.60,
  xmin=-0.2, xmax=4.2,
  xtick={0,1,2,3,4},
  xticklabels={Baseline,{+ Actionable\\defs},{+ Image\\grid},{+ SKU\\batching},{+ Tag\\routing}},
  ytick={0.20,0.30,0.40,0.50,0.60},
  yticklabel={\$\pgfmathprintnumber[fixed,precision=2]{\tick}},
  ylabel={Held-out test \$/100NC},
  xlabel={Implementation step},
  grid=none,
  axis lines=left,
  tick align=outside,
  axis line style={draw=black!45},
  tick style={draw=black!45},
  tick label style={font=\scriptsize, color=black!70},
  xticklabel style={align=center},
  label style={font=\scriptsize},
  clip=false,
]
\addplot[wfPurple, very thick, mark=*, mark size=2.3pt] table[x=step, y=cost_per_100nc] {data/az_path_points.dat};
\node[anchor=south, font=\scriptsize, text=black!75] at (axis cs:0,0.5563362609786701) {\$0.556};
\node[anchor=south, font=\scriptsize, text=black!75] at (axis cs:1,0.4407035175879397) {\$0.441};
\node[anchor=south, font=\scriptsize, text=black!75] at (axis cs:2,0.2566091954022989) {\$0.257};
\node[anchor=south, font=\scriptsize, text=black!75] at (axis cs:3,0.22053824362606234) {\$0.221};
\node[anchor=south, font=\scriptsize, text=black!75] at (axis cs:4,0.20968660968660968) {\$0.210};
\node[anchor=south, font=\scriptsize, text=wfTeal] at (axis cs:0.5,0.4985198892833049) {-\$0.115};
\node[anchor=south, font=\scriptsize, text=wfTeal] at (axis cs:1.5,0.3486563564951193) {-\$0.184};
\node[anchor=south, font=\scriptsize, text=wfTeal] at (axis cs:2.5,0.2385737195141806) {-\$0.036};
\node[anchor=south, font=\scriptsize, text=wfTeal] at (axis cs:3.5,0.215112426656336) {-\$0.011};
\end{axis}
\end{tikzpicture}
  \caption{Incremental improvement of the primary metric after each additive change to the system, measured on the held-out test set.}
  \label{fig:az}
\end{figure}

\begin{figure}[t]
  \centering
  \includegraphics[width=0.95\columnwidth]{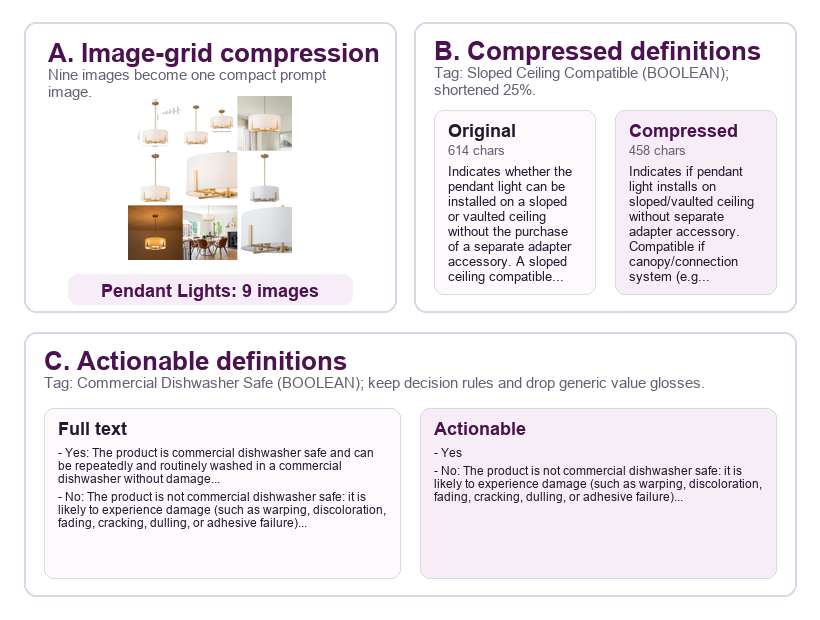}
  \vspace{-0.6em}
  \caption{Examples of image-grid compression, compressed definitions, and actionable definitions.}
  \vspace{-0.8em}
  \label{fig:examples}
\end{figure}

The held-out test path is a deployment evaluation rather than the primary effect estimator. Along this path, actionable definitions reduce \metric{} from \$0.556 to \$0.441 by removing low-value explanatory text while preserving decision guidance. Image-grid compression then reaches \$0.257, the largest single evaluation step, because the model inspects relevant views in a compact visual summary \citep{kim2024imagegrid,xu2025collageprompt}; the gain is dominated by cost reduction (API cost drops from $\$35.08$ to $\$17.86$ per $100\mathrm{K}$ tag tuples, while flag precision changes from $75.0\%$ to $74.6\%$). SKU-level tag separation reaches \$0.221 by avoiding prompts that mix shared and variant-specific tags \citep{hongwimol2025gavel}. Tag-type routing yields the selected configuration at \$0.210 by using simpler classification for Boolean-style decisions and richer verification for more complex tags. Figure~\ref{fig:examples} shows representative inputs.

\subsection{\texorpdfstring{Error Analysis}{Error Analysis}}

The selected configuration Z substantially reduces \metric{}, but the remaining errors are still operationally important. On the $3{,}447$ labeled held-out tag tuples, Z catches $1{,}207$ of $1{,}414$ true errors, misses $207$, and flags $408$ already-correct tags ($1{,}615$ labeled flags). Across all $9{,}972$ held-out tag tuples, Z flags $3{,}417$ tags and emits $3{,}047$ suggested replacements, of which $3{,}027$ name an allowed value. Automatic-replacement scoring is narrower: $1{,}268$ actions are evaluable ($743$ correct fixes, $159$ wrong fixes on true errors, and $366$ false-alarm replacements). The harder problem is deciding whether evidence justifies replacement and choosing exact values.

\section{Discussion}

A top-ranked configuration from experimentation set search is not immediately deployable as a production rollout plan: it bundles model, prompt, batching, routing, and input changes without showing which changes caused the gain, which low-effort changes should ship first, or what to roll back after a regression. Matched effect analysis estimates which design factors matter across contexts, and the implementation path gives each factor a clear deployment scope. The resulting order supports incremental rollout and rollback: actionable definitions, image-grid compression, SKU-level tag separation, and tag-type routing. This lowers operational risk, delivers measured gains before a full rewrite ships \citep{sculley2015debt}, and turns a broad candidate set into deployable evidence.

The evaluation targets production catalog validation in one retailer catalog, one tag ontology, and one production labeling pipeline. Because inference occurs on batched prompts and SKU-level groups while correctness is observed only for some tag values, we run the full held-out stream and use directly scorable automatic replacements to estimate action quality; filtering to labeled rows would change prompt composition, action rates, and cost. We reduce overfitting by separating the experimentation, ablation, and held-out test sets and requiring deployment steps to be measured configurations rather than post-hoc interpolations. Provider pricing also affects the image-grid lever: Gemini and OpenAI reward compression through per-image overheads \citep{googleai_gemini_pricing,openai_vision_pricing}, while Anthropic Claude prices images by area \citep{anthropic_pricing}. Under Anthropic-style pricing, the image-grid step would shrink while the other levers should preserve their ordering.

\section{Conclusion}

AI-assisted exploration plus controlled ablation produced deployable evidence in this setting: image-grid compression and actionable definitions had the largest average effects, and the selected path reduced held-out cost per 100 net corrections from \$0.556 to \$0.210 ($-62\%$). Future work should replicate the study across catalogs, tag ontologies, and pricing regimes, and turn the framework into recurring evaluation infrastructure for new tag families, model releases, pricing changes, and production drift.

\section*{Generative AI Usage Disclosure}
The authors used coding assistants (Codex CLI with GPT-5.x and Cursor with Claude \& Composer models) to implement 142 different tag validation model variants, to guide literature review, and to help edit the manuscript. The tag validation models themselves use Gemini 3.1 Flash Lite preview. The authors reviewed AI-generated code and tag value suggestions and provided feedback to coding assistants to improve the model variants. No GenAI tools were used to specify experimental design, create ground truth labels for product data, or to measure results.

\bibliographystyle{ACM-Reference-Format}
\bibliography{references}

\end{document}